\documentclass{article}

\usepackage[margin=1in]{geometry}

\usepackage{graphicx} 
\usepackage{color}
\usepackage{comment}
\usepackage{amsthm}
  \newtheorem{theorem}{Theorem}
    \newtheorem{claim}[theorem]{Claim}
    \newtheorem{observation}[theorem]{Observation}
        \newtheorem{proposition}[theorem]{Proposition}
    \newtheorem{lemma}[theorem]{Lemma}

    \theoremstyle{definition}
    \newtheorem{example}{Example}
        \newtheorem{definition}{Definition}

        \newtheorem{remark}{Remark}

    \usepackage{amsmath,amsfonts}
    \usepackage{bbm}
    \usepackage{url}

\newcommand{\aviad}[1]{{\color{blue}{}}}
\newcommand{\newar}[1]{{\color{blue}{{}}}}
\newcommand{\Aviad}[1]{{\color{blue}{}}}
\newcommand{\gagan}[1]{{\color{red}{}}}

\newcommand{\hql}{\widehat{s_L}}

\newcommand{\E}{\mathbb{E}}
\newcommand{\eps}{\varepsilon}

\newcommand{\hb}{\hat{b}}

\newcommand{\qmL}{s_L^{(1/2)}}

\providecommand{\Opt}{\ensuremath{\mathsf{Opt}}}
\newcommand{\BNE}{\ensuremath{\mathsf{BNE}}}
\newcommand{\SW}{\ensuremath{\mathsf{SW}}}

\title{Beyond IDV: Mechanism Design for Matchdependent Valuations%
\footnote{The authors thank Yaonan Jin for insightful discussions about Price of Anarchy in First-Price Auctions~\cite{Jin25-private}. The authors are also grateful to anonymous reviewers and AI models for useful feedback and suggestions.}}
\author{Gagan Aggarwal\\Google Research \and Aviad Rubinstein\\Stanford University and Google Research}
\date{}

\begin{document}

\maketitle

\begin{abstract}
Standard models of interdependent values assume that an agent's valuation depends on the private signals of all other agents globally. However, in many modern bilateral markets, interdependence is inherently local: an agent's value depends specifically on the hidden signal of the partner they are allocated with. This paper introduces a new model called Matchdependent Valuations (MDV) to address these settings. We study mechanism design in this new model, and explore the landscape of what is (im)possible for exact and approximate welfare-maximization. We also analyze the Price of Anarchy for First-Price Auctions in this setting. Our results provide a theoretical foundation for markets where your partner is as important as whether you are allocated.



\end{abstract}



\clearpage

\section{Introduction}
The standard assumption in much of the mechanism design literature is that agents have private values — an agent’s willingness to pay depends solely on their own private information. However, this assumption fails to capture the complexity of many real-world markets where values are fundamentally interdependent. Since the seminal work of Milgrom and Weber~\cite{MW82}, the Interdependent Values (IDV) model has addressed settings where an agent’s value depends on information (signals) held privately by others. While this framework has been instrumental in modeling scenarios like oil lease auctions — where the value of the item is common but uncertain — it typically assumes that the interdependence is ``global'' or allocation-independent. That is, the signals of other agents affect my value regardless of who else is allocated. However, in many modern markets, interdependence is inherently \emph{allocation-dependent} and {\em local}.

In this paper, we introduce a new model that we call {\em Matchdependent Valuations} (MDV).
In this setting, the mechanism must select a pair of agents, and an agent's value depends specifically on the private characteristics (``signal'') of the agent they are allocated with. Unlike standard IDV auctions where the value for getting allocated depends on the private signals of all the agents, here the agent's value depends only on the private signal of the agent that gets matched with it in the allocation.



\subsection{Motivation}

Our prime motivating application is co-advertising, especially in the context of GenAI. Consider the following example from~\cite{DMPXZ24} of an AI agent displaying a joint ad creative alongside a vacation-planning response:
\begin{quote}
    {\em ``Fly to paradise with \underline{Maui Airlines} and experience the magic of Hawaii at \underline{Stingray Resort}.
Stunning views, luxurious accommodations, and endless activities await. Book your dream
vacation today and create unforgettable memories.''}
\end{quote}
If the accommodations slot is allocated to a luxury hotel, the value of the airline slot may be significantly higher than if that accommodations slot were occupied by a budget hostel. Here, the airline’s value is intrinsically tied to the hidden quality signal of the hotel. Conversely, there could be a substitution effect in play whereby the two ads are competing businesses, like two hotels, and their value is inversely correlated with the quality of the other ad. This creates a bidirectional Match-Dependence where neither party knows the other's signal ex-ante, yet their joint welfare is maximized only through compatibility. 

Beyond GenAI advertising, our MDV model can also be applicable to numerous other scenarios. Examples include:
\begin{itemize}
    \item Procurement with complementary suppliers: A government agency or firm has a single project requiring two complementary capabilities — for example, construction and architecture design. It must select one supplier of each type. A contractor's cost of completing the project can depend heavily on the other contractor's privately known quality or reliability, e.g. construction costs can depend a lot on the precision of blueprints and turnaround time for addressing design questions.
    \item Cross-disciplinary teams: A funding agency wishes to award a single interdisciplinary grant to a pair of researchers from two different fields. A researcher's value for the grant may depend on the privately known quality of her prospective collaborator.
    \item Retail Anchor Placements / Co-Branding: A commercial real estate developer allocates two adjacent "anchor" storefronts in a shopping center to two different retail brands. The value of the location for a high-end brand depends on the prestige and operational quality of its neighbor.
\end{itemize}

\begin{remark}[bipartite vs ``roommates'' model]
    In most of these applications, the pair is selected from a 2-sided market (e.g.~hotels and airlines in the example of AI-generated ads). In other applications, it is feasible to select any pair of agents (e.g.~2 competing hotels). For concreteness, throughout the paper we present our model and results in the language of a bipartite market, but the model and most of our results easily extend to the latter ``roommates''-type model as well. (An exception is Theorem~\ref{thm:PoA-identical} where we conjecture that the result holds also for the complete graph, but the proof for the bipartite case is already quite technical and does not generalize easily to the complete graph case.)
\end{remark}

\subsection{Our Contributions}
Our main conceptual contribution is the introduction of Matchdependent Valuations (MDV), a theoretical framework designed for markets where an agent's value depends on the private signal of their partner. We consider a bipartite environment where $n = n_L+n_R$ agents have private single-dimensional qualities (signals). The value of an agent $i$ allocated with agent $j$ is given by a function $v_i(s_i, s_j)$, which depends on both agents' private signals%
\footnote{Note that $v_i(s_i, s_j)$ depends on the signal $s_j$ of its partner, but it does not directly depend on the identity $j$ of its partner.}. In contrast to the standard IDV model, the valuations are {\em allocation-dependent}, but the dependence is {\em local}. We note here that an MDV environment is a structured instance of the Interdependent Public Projects framework of \cite{CohenFMT23}: one can
regard each feasible pair as an alternative, with an agent's value for
an alternative depending on her own signal and the signal of her partner.

We complement this conceptual contribution with technical results that chart the territory of possibilities of mechanism design in this model, proving several results of (im)possibility of exact or approximate social welfare maximization under different assumptions. We highlight some of these results below, deferring formal definitions of assumptions to Section~\ref{sub:assumptions}.

\subsubsection*{Welfare-maximizing mechanisms}
\begin{quote}
    {\bf Question 1} {\em When can a mechanism designer maximize welfare exactly?}
\end{quote}

As noted earlier, an MDV environment is a structured instance of the
Interdependent Public Projects framework of \cite{CohenFMT23}. Consequently, their general characterization
of ex-post implementability applies to our setting, and yields an EPIC mechanism when those conditions are met.
However, the local, allocation-dependent structure of MDV allows us to identify {\em familiar economic conditions} under which the welfare-maximization
rule is implementable. In particular, in Section~\ref{sec:IC}, we show that when valuations are monotone, signal-homogeneous, and either (i) all Submodular-over-Signals (Sub-oS), or (ii) all Supermodular-over-Signals (Sup-oS), an agent's welfare-maximizing partner moves monotonically as her signal increases, yielding an explicit EPIC mechanism without requiring single crossing.

\gagan{changed above para to talk about the cohen etc paper}

   This contrasts with the intuition from known results from the (``global'') IDV setting. In particular, the MDV setting does not need the Single-Crossing condition (SC)~\footnote{SC implies that the influence of an agent's signal on its own value is at least as high as its influence other agents' values when all other signals are held fixed, see Section~\ref{sec:prelims} for the definition. (We remark that~\cite{CohenFMT23} define an extension of SC which they call {\em Strong SC} and use it to derive implementability for ``decomposable valuations''; the valuations we consider generally do not satisfy this decomposability condition.)}, in contrast to known results in the IDV where SC plays a crucial role:
    \begin{itemize}
        \item Even without allocative externalities, welfare-maximization in ex-post equilibrium is impossible unless the valuation functions satisfy the single-crossing condition~\cite{Maskin92}. 
        \item Even with Submodularity-over-Signals but without the SC condition (similar to the conditions for our result above), no deterministic, Ex-Post Incentive Compatible (EPIC) mechanism can achieve a bounded approximation ratio for social welfare~\cite{EdenFFGK24}. Furthermore, no randomized EPIC mechanism can achieve an approximation ratio better than $1/2$ for social welfare~\cite{EdenFFGK24}.
        \item 
        There are no known positive results for valuations that do not satisfy the SC condition, but do satisfy Supermodularity-over-Signals. 

    \end{itemize}

While a welfare-maximizing EPIC mechanism is possible for uniformly Sup-oS and Sub-oS instances, we identify a sharp boundary where impossibility sets in. We show that welfare maximization becomes impossible for any IC
mechanism if the market exhibits mixed externalities — specifically, if one side of the market is Sub-oS and the other is Sup-oS. In mixed instances, the ``settling'' incentives of the Sub-oS side of the market come into conflict with the incentives of the Sup-oS side, which seeks ``top-tier'' partners. This clash implies that no single payment rule can align incentives for both sides simultaneously.

\paragraph{Technical insight for question 1:} The key structural insight for obtaining our exactly optimal EPIC mechanism is observing that as an agent increases their bid, their match changes monotonically: monotonically improving for Sup-oS, and monotonically worsening for Sub-oS.

\subsubsection*{Approximately-welfare-maximizing mechanisms}    
\begin{quote}
    {\bf Question 2} {\em When can a designer approximately maximize welfare?}
\end{quote}

    In Section~\ref{sec:approx-hardness}, we show that without assumptions like SC and Sub-oS/Sup-oS, no IC mechanism can approximate the social welfare to within a constant-factor.
    However, if SC holds and one side is Sub-oS, we provide a constant-factor approximation. This highlights the usefulness of the SC condition for obtaining approximately efficient mechanisms in MDV, even though it does not seem particularly useful for exactly optimal ones. 


\subsubsection*{First Price Auctions}

\begin{quote}
    {\bf Question 3} {\em Is it reasonable to just run a first-price auction?}
\end{quote}
    
We also analyze the Price of Anarchy of two simple variants of First-Price Auction%
\footnote{We focus on First-Price Auction as it is arguably the most important and ubiquitous auction format. Furthermore, Second-Price Auction analysis has some limitations in the IDV/MDV settings (it is not truthful and no-overbidding assumptions are problematic); see a short discussion in our Related Work section. We leave the exploration of Price of Anarchy in mechanisms beyond First-Price Auction for future work.} (FPA) for the MDV setting: MDV-blind and MDV-aware\footnote{See Section~\ref{sec:poa} for definitions.}.  In global IDV settings, the Price of Anarchy (PoA) can be inverse-polynomially small in the number of agents due to the cascading effect of correlated signals, even when the valuations satisfy the SC condition. 
In contrast, we show constant PoA for MDV under certain conditions.
    \begin{itemize}
        \item For MDV-aware FPA, we show that, subject to an ex-ante IR assumption, the expected PoA is $\Omega(1)$ assuming valuations satisfy Single-Crossing and are Sub-oS. Interestingly, our proof uses an extension of the Smoothness Framework~\cite{roughgarden2015intrinsic,SyrgkanisT13} to interdependent and matchdependent valuations. This is in contrast to~\cite{EdenFTZ21} who highlight that ``the smoothness framework is unsuitable for IDV settings''.
        \item For MDV-blind FPA, we show that the PoA is $\Omega(1)$ when the valuation functions are uniform across agents, i.e. $v_i(s_i,s_j) = f(s_i,s_j)$ for {\em any} function $f$.
    \end{itemize}

\paragraph{Technical insight for question 3:} Our technically most involved result is the last result, which bounds the PoA for MDV-blind FPA. The core, potentially of independent interest beyond the entire MDV model, is a proposition about the standard private-value FPA. We show that, roughly (see Proposition~\ref{prop:PoA-probability} for a formal version), in a standard private-value FPA, if agent $i_A$ has a high value $v_A$ that ``should'' win the auction then at least one of the following happens.
\begin{itemize}
    \item Good probability: it usually does win the auction; or
    \item Good welfare: it usually loses to a competitor with value  almost as high as $v_A$.
\end{itemize}

\subsection{Directions for Future Work}
There are several interesting research directions for future work. In particular, it would be interesting to extend the framework to general feasibility graphs and consider settings where the outcome is a matching rather than just an edge. It would also be interesting to see how the results change with a different information structure, e.g. if the agents have publicly known signals, but the functions $f_i$ mapping signals (theirs + their partner's) to values are privately held by agents. Another interesting direction is to analyze the Price of Anarchy of other simple mechanisms like the second-price auction.

\section{Related Work}

Our work is most closely related to respective lines of literature on IDV~\cite{MW82} and allocative externalities~\cite{JM01,JM06}. Our MDV model can also be seen as a special case of the Interdependent Public Projects~\cite{CohenFMT23} model that generalizes both IDV and allocative externalities. \\

{\bf Interdependent Public Projects}
In the Interdependent Public Projects model~\cite{CohenFMT23}, the mechanism chooses from a set of social alternatives (``public projects''); each agent has a value for each social alternative, where, similar to the IDV model, the value is a function of private signals received by all agents. Our MDV model can be formulated in this language where each possible edge is a social alternative, the value of the allocated agents depends on their respective signals, and all other agents have value zero%
\footnote{We're grateful to an anonymous community member for pointing out this connection.}. 

On a technical level, \cite{CohenFMT23} characterizes  all social choice functions that are ex-post IC and IR implementable.  Of course, this includes our ex-post IC mechanisms; in particular, our payment rule is a special case of theirs. However, it is not obvious how to relate their general characterizations to properties from the IDV literature such as Submodular-over-Signals. (Furthermore, their impossibility results do not extend to interim IC while ours do%
\footnote{In fact, our impossibility constructions can still be seen as applications of~\cite{CohenFMT23}'s universal characterization to our specific instances. In our case, we simply get the stronger impossibility against interim IC for free because in our hard constructions one side has fixed, publicly known signals. }.) \\

\textbf{Interdependent Valuations}:
Our work extends the IDV model of~\cite{MW82} to capture settings where an agent's value depends specifically on the signal of the agent they're allocated with. 
Note that our MDV model is incomparable to IDV (with the exception of interdependent public projects described above) because (1) IDV is more general in the sense that an agent's utility depends on {\em all} other agents' signals; (2) IDV model is less expressive because an agent's utility doesn't depend on the allocation of other agents. MDV is also distinct from sparse-dependence models of interdependent
values, such as \cite{EdenGZ22}. In those models, the set of other
agents whose signals can affect a given agent's value is fixed
independently of the realized allocation and has bounded size. In MDV,
the relevant other signal is instead selected endogenously by the
allocation. Thus MDV is not simply the $k=1$ case of sparse interdependent values.
\gagan{added the above sentence about edengz22}

Over the past decade, there has been a leap in our understanding of this setting from an approximation point of view using assumptions such as single crossing, homogeneous, and submodular/subadditive over values, e.g.~\cite{RoughgardenT16,EdenFFG18,EdenFFGK24,AmerT21,EdenGZ22,CohenFMT23,EdenFGMM23,BirmpasELR24,MaurasMR24,EdenFMM24,DobzinskiEGST25,FeldmanMMR25}; we build on some of the notions developed in these works when considering classes of instances as introduced in Subsection~\ref{sub:assumptions}. 

On a technical level, our results for IC exact mechanisms are not particularly close to intuition built from this impressive line of works; for example, we're not aware of any paper that uses Sup-oS to get positive results. 
Furthermore, in the IDV setting an important technique is ``sampling'': exclude a constant fraction of bidders from the auction, but use their (truthfully reported by default) signals to estimate the aggregate contribution to values from signals~\cite{EdenFFGK24}. In the MDV setting, this technique is clearly useless because we need the signals of the two agents who eventually get allocated, so we cannot learn useful information from signals of excluded agents (at least assuming independent signals, as we do throughout this paper). \\

Particularly relevant to our PoA results is \cite{EdenFTZ21}, who study PoA in the IDV model. They focus on what variants of second price auctions, ``GVA'' and ``privatized second price auction'', that are roughly analogous to our MDV-aware and MDV-blind auctions, respectively, but with second-price instead of first-price. In contrast to~\cite{EdenFTZ21}, we choose to focus on first-price because: (i) truthful bidding, a key appeal of second-price auction, is anyway not available in MDV (or IDV) setting, and (ii) the ``no over-bidding'' condition, that is critical to analyzing second-price auctions, can be unnatural in MDV/IDV settings because strategic agents sometimes {\em should} ``over-bid'', i.e.~it can be a strictly best response  (see e.g.~the proof of Theorem 3.4 of~\cite{EdenFTZ21}).\\

\textbf{Allocative Externalities}: Our work is also related to the literature on allocative externalities~\cite{JM01,JM06,Aseff2008, Brocas2013}, where the value of an agent depends on the allocation of others. ~\cite{JM01} extend the interdependence framework to consider allocative externalities in addition to informational externalities, such that an agent's value depends both on others' signals as well as on the resource allocation of others. They give an impossibility result for the generic setting with multidimensional signals and allocative externalities, showing that efficient Bayesian Incentive Compatible (BIC) mechanisms are impossible in this setting. Intuitively, this impossibility stems from the number of constraints arising from incentive compatibility conditions exceeding the degrees of freedom available to the mechanism designer. In our model, the interdependence is local, and hence sparse, allowing us to bypass this generic impossibility and construct a welfare-maximizing EPIC mechanism under certain assumptions. Building on this foundation, subsequent work explored specific structures of these externalities: ~\cite{Aseff2008} analyzed identity-dependent externalities, deriving optimal auctions that handicap strong agents to manage the "pain" of losing to specific rivals, while~\cite{Brocas2013} examined type-dependent externalities, showing that efficiency may require withholding the good from high types if their winning inflicts too much harm on others.

\section{Preliminaries}
\label{sec:prelims}
\subsubsection*{Main model: Mechanism Design with Matchdependent Valuations}
\begin{itemize}
    \item {\bf Agents and feasible allocations:} There are two sets of $n_L,n_R$ agents (each, respectively), and we consider the complete bipartite graph with those agents as the vertices. Each single edge of the graph forms a feasible allocation. If edge $(i,j)$ is allocated, we will say that $i$ and $j$ are allocated/matched.
    \gagan{I kept the graph notation for feasibility as we frequently use the word edge to define a feasible allocation }
    \item {\bf Information structure:} Each agent $i$ has a private signal $s_i \in \mathbb{R}_{\ge 0}$. All other instance parameters are public knowledge.
    \item {\bf Valuations:} In full generality, the value of agent $i$ with signal $s_i$ for matching with agent $j$ with signal $s_j$ is given by $v_i(s_i,s_j)$.
\end{itemize}

We analyze the performance of three mechanisms in this model: two different variants of First-Price Auction (FPA), and incentive compatible (IC) mechanisms.
\paragraph{Price-of-Anarchy of First-Price Auctions}
We study the Price-of-Anarchy (PoA), aka the ratio between expected welfare the worst case (Bayesian) Nash equilibrium and at the optimal allocation.
$$
\mathsf{PoA} := \inf_{B\in \BNE}\frac{\E[\SW](B)]}{\E[\Opt]}.
$$
We consider both full information settings, and Bayesian settings where valuation functions are common knowledge and signals are drawn from common priors (and the solution concept becomes Bayesian Nash equilibrium). 

We consider two variants of FPA in the MDV model:
\begin{itemize}
    \item {\bf MDV-Blind FPA:} Treat bids as values: Allocate to the edge that maximizes the sum of bids, and charge the endpoints their bids.
    \item {\bf MDV-aware FPA:} Treat bids as signals: Compute each agent's value assuming everyone's bids were their true signals. Allocate to the edge with highest total computed value on its endpoints, and charge each endpoint its computed value as a price. 
\end{itemize}
For both FPA models we assume a uniformly random tie-breaking and nonnegative bids.

\paragraph{IC mechanisms} Every agent reports their signal and the mechanism uses the reported signals to compute allocations and payments. The IC condition requires that reporting their true signal is (weakly) optimal for each agent assuming all other agents report their true signals. 
    We particularly consider the following (standard) variants of this IC condition:
    \begin{itemize}
        \item {\em Bayesian IC (BIC)}: For each realization of an agent's type (signal), their IC condition holds in expectation over all other agents' signals. (I.e.~truthful reporting is a Bayesian Nash equilibrium.) 
        \item {\em Ex-post IC (EPIC)}: The IC condition holds for any realization of all agents' types. (I.e.~for any realization of all types, truthful reporting is pure Nash equilibrium.)  
    \end{itemize}
    We also consider a closely related desideratum of {\bf Individually rational (IR)}, i.e.~when all agents report their signals truthfully, no agent is worse off after participating in the mechanism. We will mostly focus on {\em ex-post IR}, which requires that the IR condition holds conditioned on any realization of signals. We will also use the weaker notions of ``interim IR'', IR holds in expectation over peers' types; and ``ex-ante IR'', IR holds in expectation over {\em all} signals. 

\subsection{Classes of instances}\label{sub:assumptions}

In full generality, the MDV model trivially leads to extremely pessimistic impossibility  results. In this section we introduce various natural assumptions inspired by the IDV literature (and more generally by the auction literature). 
Throughout this paper, we assume that the valuation functions $v_i(s_i,s_j)$ are {\bf continuous} in their inputs and {\bf non-negative}. 


\paragraph{Single-Crossing}
A valuation profile satisfies {\em single-crossing} if, for any agent $i$, a change in $i$'s signal affects $i$'s value (weakly) more than  anyone else.
$$
v_i(s_i+\delta,s_{j}) - v_i(s_i,s_{j}) \ge v_j(s_{j},s_i+\delta) - v_j(s_{j},s_i) \;\;\; \forall i,j,s_i, s_{j}, \delta \ge 0.
$$

\paragraph{Monotonicity}
We consider two variants of monotonicity:
\begin{itemize}
    \item The instance is {\em match-monotone} if for any feasible pair $i,j$, $i$'s value is monotone non-decreasing in $j$'s signal.
    \item The instance is {\em self-monotone} if for any feasible pair $i,j$, $i$'s value is monotone non-decreasing in its own signal.
\end{itemize}
If the instance satisfies both, then it is {\em monotone}.

\paragraph{Homogeneous}
For any agents $i,j,j'$, change in $i$'s signal has the same impact on the values of $j,j'$:
$$ v_j(s_j,s_i) = f_j(s_j) + f(s_i).$$
Where $f$ is the same across every $j$ that is a feasible match of $i$.

\paragraph{Signal-homogeneous}
For any agents $i,j,j'$, change in $i$'s signal has the same impact on the values of $j,j'$ --- {\em whenever $j,j'$ have the same signal}:
$$ v_j(s_j,s_i) = f_j(s_j) + f(s_j,s_i).$$
Where $f$ is the same across every $j$ that is a feasible match of $i$.



\paragraph{X over Signals (X-oS)}
Previous work on the IDV setting connected it to popular classes of set valuation functions (submodular, subadditive, etc)  that capture different degrees of complement-freeness, i.e.~the idea that a higher signal has (weakly) more effect when other signals are lower. 
We particularly focus on the class of Submodular-over-Signals valuations: 
\begin{itemize}
    \item {\bf Submodular-over-Signals (Sub-oS)} 
$$
v_i(s_i,s^{'}_{j})-  v_i(s_i,s_{j}) \ge v_i(s^{'}_i,s^{'}_{j}) - v_i(s^{'}_i,s_{j})  \;\;\; \forall s_{j} \le s^{'}_{j}, s_{i} \le s^{'}_{i}.
$$
\end{itemize}


It turns out that in our setting it is also helpful to consider the ``opposite'' class of {\em super}-modular valuations:
\begin{itemize}
\item {\bf Supermodular-over-Signals (Sup-oS)} 
$$
v_i(s_i,s^{'}_{j})-  v_i(s_i,s_{j}) \le v_i(s^{'}_i,s^{'}_{j}) - v_i(s^{'}_i,s_{j})  \;\;\; \forall s_{j} \le s^{'}_{j}, s_{i} \le s^{'}_{i}.
$$
\end{itemize}


\paragraph{Applying SC with Sub-oS}
The following claim shows that when we have both Sub-oS ({\em even on one side}) and SC (on both sides), we can, in some sense, ignore the interdependence component up to a constant factor. 
\begin{claim}\label{claim:SC+Sub-oS}
    For any agents $i,j$ and respective signals $s_i,s_j$, if the values of both satisfy SC and the value of $i$ satisfies Sub-oS, we have
    \begin{align}\label{eq:approx-separable}
    v_i(s_i,s_j) + v_j(s_j,s_i) \le O(v_i(s_i,0) + v_j(s_j,0)).
\end{align}
\end{claim}
\begin{proof}
$v_i(s_i,s_j) + v_j(s_j,s_i)$ is upper-bounded by:
\begin{align*}
     & \le 2v_i(s_i,s_j) - v_i(0,s_j) + v_j(s_j,0) && \text{($i$-signal SC)}\\
    & \le 2(v_i(s_i,0)  - v_i(0,0) + v_i(0,s_j) ) - v_i(0,s_j) + v_j(s_j,0) && \text{(Sub-oS)} \\
    & = 2v_i(s_i,0)  - 2v_i(0,0) + v_i(0,s_j)  + v_j(s_j,0) \\
    & \le 2v_i(s_i,0) - 2v_i(0,0)  + (v_i(0,0)  + v_j(s_j,0) - v_j(0,0)) + v_j(s_j,0) && \text{($j$-signal SC)} \\
    & = 2v_i(s_i,0) - v_i(0,0)  + 2v_j(s_j,0) - v_j(0,0)  \\
    & \le 2v_i(s_i,0)  + 2v_j(s_j,0) && \text{(Non-negativity)}  \\
\end{align*}   
\end{proof}

\section{IC Mechanisms}\label{sec:IC}
Our main contributions in this section are as follows:
\begin{itemize}
    \item We describe a natural mechanism, and identify classes of instances where our mechanism is guaranteed to be ex-post IC
    and achieves optimal social welfare.
    \item We give an example that does not satisfy these conditions where no Bayesian IC mechanism can obtain any constant factor \aviad{sublinear in number of edges?} approximation of the social welfare. 
\end{itemize}

\subsection{An EPIC mechanism}
The mechanism always allocates the welfare-maximizing allocation, as computed by taking the bids to be agents' signals. 
The key structural observation is that, as an agent's signal increases, the welfare-maximizing allocation moves her monotonically through potential partners -- toward lower-signal partners under Sub-oS and toward higher-signal partners under Sup-oS. So each adjacent switch can be priced at the critical signal where she is indifferent, and these local payments telescope to yield EPIC. 

More concretely, to define $i$'s payment given bid $b_i$, we  consider all possible alternative bids $b^{'}_i$ that $i$ could have made.
As we vary the $b^{'}_i$ along the interval $[0,b_i]$, $i$'s allocation changes at various ``critical'' bids. 
For each change in allocation, we charge $i$ for the change in utility it would have if its signal was exactly the critical bid. $i$'s payment is the total change in values across all critical bids. Note that this is a specialization of the general payment rule in \cite{CohenFMT23} and is enabled by the monotonicity of the welfare-maximizing allocation.

We now describe the payment rule more formally.

\paragraph{Critical bids}
Fix all the other bids $b_{-i}$.
Let  $b_i^{(0)} < b_i^{(1)}< b_i^{(2)} \dots $ denote the critical bids where $i$'s match in the welfare-maximizing allocation changes. (In particular, $b_i^{(0)}$ is the minimum bid such that $i$ is matched at all in the  welfare-maximizing allocation, unless it is matched even at bid $0$.)  Let   $j_i^{(0)}, j_i^{(1)}, \dots $ denote the corresponding agents $i$ would be matched with at each critical bid. 
For notational convenience, we allow for a dummy match $j_i^{(k)} = 0$, 
which means that at the $k$-th critical bid $i$ would be unallocated (and receive utility $0$); in particular, we denote $j_i^{(-1)} = 0$. 

\paragraph{The payment rule}
Then $i$'s payment is defined as:
\begin{align}\label{eq:mechanism}
    \text{$i$'s payment with bid $b_i$} := \sum_{k:b_i^{(k)}<b_i}v_i(b_i^{(k)},b_{j_i^{(k)}}) - v_i(b_i^{(k)},b_{j_i^{(k-1)}})
\end{align}

Intuitively, this formula is analogous to the payment characterization derived from the Envelope Theorem (e.g.~\cite{myerson1981optimal}): by charging the agent the cumulative ``value jump'' at every threshold where their match changes, we ensure their net utility grows at exactly the rate required for incentive compatibility.

\subsection{Sufficient conditions}
\begin{theorem}\label{thm:sufficient-IC}
    Our candidate mechanism is ex-post IC in any signal-homogeneous, monotone
    instance, and either (i) all the valuations are Sub-oS; or (ii) all the valuations are  Sup-oS. 
\end{theorem}

We first prove an auxiliary claim that analyzes how the matching changes as an agent changes their bid. 
\begin{claim}\label{claim:structure-IC}
    Consider any signal-homogeneous, monotone 
    instance and fix some agent $i$. Then, 
    \begin{itemize}
        \item If the utilities are Sub-oS, then $i$ has one minimum critical bid where it switches from unallocated to allocated, and with every subsequent critical bid it is demoted to a lower-signal match.
        \item If the utilities are Sup-oS, then $i$ has one minimum critical bid where it switches from unallocated to allocated, and with every subsequent critical bid it is promoted to a higher-signal match.
    \end{itemize}
\end{claim}
\begin{proof}
Fix all other bids, and consider any critical bid $b^{(k)}_i$ for agent $i$. First, as we increase $i$'s bid, by monotonicity, the total welfare of matching $i$ to any other fixed agent can only increase. In particular, if below the critical bid the welfare corresponding to allocating to $i$ is higher than the welfare of allocating to any pair that excludes $i$, it will also be higher above the critical bid.   Therefore, once an agent is allocated it will remain allocated for all higher bids. 

Now suppose that at the critical bid the welfare-maximizing allocation switches $i$'s match from $j$ to $\ell$, where $s_j < s_{\ell}$. By match-monotonicity, both $j,\ell$ derive higher value from matching to $i$ when its signal is above the critical bid. But under Sub-oS, we have that $\ell$'s value for matching with $i$ increases less than $j$'s value for matching with $i$:

\gagan{Eq 3 was not correct before (see commented out equation above): Sub-oS direction was flipped, but we needed it flipped anyway. I hope :)}
\begin{align}
     v_{\ell}(s_{\ell},b^{(k)}_i+\eps) - v_{\ell}(s_{\ell},b^{(k)}_i-\eps) & = v_j(s_{\ell},b^{(k)}_i+\eps) - v_j(s_{\ell},b^{(k)}_i-\eps) && \text{(signal-homogeneous)}\nonumber\\
     & \le v_j(s_j,b^{(k)}_i+\eps) - v_j(s_j,b^{(k)}_i-\eps) && \text{(Sub-oS)} \label{eq:ell-value}.
\end{align}
Similarly, $i$'s value for matching with $\ell$ increases less than her value for matching with $j$:
\begin{align}
v_{i}(b^{(k)}_i+\eps,s_{\ell}) - v_{i}(b^{(k)}_i+\eps,s_{j}) &  \le v_{i}(b^{(k)}_i-\eps,s_{\ell}) - v_{i}(b^{(k)}_i-\eps,s_{j}) && \text{(Sub-oS)} \nonumber\\
 v_{i}(b^{(k)}_i+\eps,s_{\ell}) - v_{i}(b^{(k)}_i-\eps,s_{\ell}) &\le v_{i}(b^{(k)}_i+\eps,s_{j}) - v_{i}(b^{(k)}_i-\eps,s_{j})&& \text{(Rearranging)} \label{eq:i-value}.
\end{align}
Summing \eqref{eq:ell-value} and \eqref{eq:i-value}, we in particular  have that in total, the welfare of matching $i$ to $\ell$ increases less. Hence, if there is a change at the critical bid, it must be that $i$ is matched to $\ell$ below the critical bid, and to $j$ above.  
(The argument for Sup-oS is identical with the inequalities flipped.)
\end{proof}

\begin{proof}[Proof of Theorem~\ref{thm:sufficient-IC}]
Fix $i$. By definition of the payment rule, at each critical bid, $i$ is indifferent between the previous and current allocation/payment.
It remains to argue that as $i$'s signal moves away from this critical bid, $i$ prefers the allocation/payment on its side. 

Suppose by contradiction that $i$'s true signal is $s_i$, but $i$ strictly prefers to bid $\hb_i$ instead. 
Further suppose wlog that $\hb_i < s_i$ (the case of $\hb_i > s_i$ follows by a symmetric argument),
and let $b_i^{(k')},\dots,b_i^{(k'')}$ be all the critical bids between $\hb_i$ and $s_i$. We argue that with each critical bid moving away from $s_i$, $i$'s utility can only decrease (note that, with a fixed true signal, when changing bids  between critical bids the allocation and payment -and hence also the utility- does not change). By chaining the inequalities, this contradicts the assumption that $i$ strictly prefers to bid $\hb_i$.

To argue about the preference at each critical bid, consider critical $\hb_i < b_i^{(k)} < s_i$, and let $p_i^{(k)}$ be the corresponding payment. We consider a few cases:
\begin{itemize}
    \item {\bf Allocated vs unallocated ($k=0$):} By Claim~\ref{claim:structure-IC}, the minimum critical bid may transition $i$ from no allocation to some allocation. By self-monotonicity, $i$'s value for this allocation only increases as this signal increases above the critical bid (respectively decreases below the critical bid):
    \begin{align*}
        v_i(s_i,b_{j_i^{(0)}}) - p_i^{(0)} & = v_i(s_i,b_{j_i^{(0)}}) - v_i(b_i^{(0)},b_{j_i^{(0)}}) \\
        & \ge 0 && \text{(Self-monotonicity)} \\
    \end{align*}

    \item {\bf Worsening matches (Sub-oS):}  Consider $i$'s choice between being matched with $b_{j_i^{(k)}}$ and paying $p_i^{(k)}$ vs being matched with $b_{j_i^{(k-1)}}$ and paying $p_i^{(k-1)}$. By Claim~\ref{claim:structure-IC}, $b_{j_i^{(k)}} < b_{j_i^{(k-1)}}$. Therefore, by Sub-oS,
    \begin{align*}
        (v_i(s_i,b_{j_i^{(k)}}) - p_i^{(k)}) - (v_i(s_i,b_{j_i^{(k-1)}}) - p_i^{(k-1)}) & \ge (v_i(b_i^{(k)},b_{j_i^{(k)}}) - p_i^{(k)}) - (v_i(b_i^{(k)},b_{j_i^{(k-1)}}) - p_i^{(k-1)}) \\
    \end{align*}
    And by definition of critical payments, the RHS is $0$, aka $i$ indeed prefers $b_{j_i^{(k)}}$ and paying $p_i^{(k)}$.

    \item {\bf Improving matches (Sup-oS):}  Analogous to Sub-oS case.
\end{itemize}

\end{proof}

\subsection{Some counterexamples}
We show a couple of examples that exhibit how even under mild violations of the sufficient conditions, neither our mechanism nor any BIC mechanism  can maximize the social welfare. In the first example the instance 
satisfies monotonicity, single-crossing, and signal-homogeneity, but the valuations of one side are Sup-oS, and the other side Sub-oS. In the second example, the instance 
satisfies monotonicity, single-crossing, and Sup-oS, but the valuations satisfy a multiplicative instead of additive homogeneity.

Both examples have a common structure: (i) There are three agents $A,B,C$, where $A$ can match with either $B$ or $C$; 
(ii) $A$ has two possible types, and $A$'s relative preference for matching with $B$ is stronger when she has the high type; (iii) The social welfare would be optimized if $A$ matches with $B$ iff she has the low type. 

\begin{observation}
    Under the above conditions, no Bayesian IC mechanism can optimize the social welfare.
\end{observation}
\begin{proof}
    By (iii), optimizing social welfare requires matching $A$ to $B$ when she has the low type and to $C$ when she has the high type. By (ii), any payment scheme that incentivizes her to report ``low type'' and match to $B$ when she has the low type also incentivizes her to report the same when she has the high type. 
\end{proof}

\begin{example}[Mixed Sub-oS and Sup-oS is insufficient]\label{example:mix-sub-sup} \hfill

\noindent {\bf Instance:} We have 3 agents $A,B,C$ with the following values for being matched to another agent of signal $s'$:
\begin{itemize}
    \item $v_A(s_A,s') = 2s_A - (0.3)s_A \cdot s' + (0.4)s'$
    \item $v_B(s_B,s') = s_B + 3/2 + (s_B \cdot s')$
    \item $v_C(s_C,s') = s_C + (s_C \cdot s')$
\end{itemize}
We cannot match $B$ with $C$. All signals are always in $[0,1]$.\\


\noindent {\bf Properties satisfied by this instance:} Monotonicity, single-crossing (because each agent has weight $\ge 1$ on their own signal and weight $\le 1$ on their match's signal), and signal-homogeneity. In addition, agent $A$'s valuation is Sub-oS, whereas agents $B,C$ have Sup-oS valuations. \\

\noindent {\bf Case analysis (conditions (ii) and (iii))}
Suppose $s_B = 0, s_C = 1$, and $s_A \in \{0,1\}$.

We have the following values:


{    \centering
    \begin{tabular}{c|c|c}
         & $s_A = 0 $ & $s_A = 1 $ \\\hline
        $v_A(s_A,s_B)$ & $0$  & $2$ \\
        $v_A(s_A,s_C)$ & $0.4$  & $2-0.3+0.4=2.1$ \\
        $v_B(s_B,s_A)$ & $3/2$  & $3/2$ \\
        $v_C(s_C,s_A)$ & $1$  & $2$ \\
         SW of matching $A,B$ & $0+3/2=1.5$ & $2+3/2 = 3.5$\\
         SW of matching $A,C$ & $0.4+1 = 1.4$ & $2.1+2 = 4.1$\\
    \end{tabular}}



\end{example}

\begin{example}[Multiplicative homogeneity is insufficient] \hfill

\noindent {\bf Instance:} We have 3 agents $A,B,C$ with the following values for being
matched to another agent of signal $s'$:
\begin{itemize}
    \item $v_A(s_A,s') = s_A \cdot (s'+100)$
    \item $v_B(s_B,s') = 10s_B \cdot \left((s')^3+\frac{1}{10}\right)$
    \item $v_C(s_C,s') = 22s_C \cdot \left((s')^3+\frac{1}{10}\right)$
\end{itemize}
We cannot match $B$ with $C$. All signals are always in $[0,1]$.\\

\noindent {\bf Properties satisfied by this instance:} Monotonicity, single-crossing,
Sup-oS, and multiplicative homogeneity. Monotonicity is immediate from the
fact that all first-order partial derivatives are non-negative. Sup-oS follows
from the non-negativity of the cross-partials. For single-crossing, note that
$A$'s own-signal marginal is at least $100$, while the marginal effect of $s_A$
on $B$'s and $C$'s values is at most $30$ and $66$, respectively. Similarly,
$B$'s own-signal marginal is at least $1$, and $C$'s own-signal marginal is at
least $22/10$, while the marginal effect of $s_B$ or $s_C$ on $A$'s value is at
most $1$. \\

\noindent {\bf Case analysis (conditions (ii) and (iii))}
Suppose $s_B = 1, s_C = 1/2$, and $s_A \in \{1/3,2/3\}$. 
We have the following values:

{    \centering
    \begin{tabular}{c|c|c}
         & $s_A = 1/3 $ & $s_A = 2/3 $ \\\hline
        $v_A(s_A,s_B)$ 
        & $\frac{1}{3}\cdot 101=\frac{101}{3}$  
        & $\frac{2}{3}\cdot 101=\frac{202}{3}$ \\
        $v_A(s_A,s_C)$ 
        & $\frac{1}{3}\cdot \frac{201}{2}=\frac{67}{2}$  
        & $\frac{2}{3}\cdot \frac{201}{2}=67$ \\
        $v_B(s_B,s_A)$ 
        & $10\cdot 1\cdot \left(\frac{1}{27}+\frac{1}{10}\right)=\frac{37}{27}$  
        & $10\cdot 1\cdot \left(\frac{8}{27}+\frac{1}{10}\right)=\frac{107}{27}$ \\
        $v_C(s_C,s_A)$ 
        & $22\cdot \frac{1}{2}\cdot \left(\frac{1}{27}+\frac{1}{10}\right)=\frac{407}{270}$  
        & $22\cdot \frac{1}{2}\cdot \left(\frac{8}{27}+\frac{1}{10}\right)=\frac{1177}{270}$ \\
         SW of matching $A,B$ 
        & $\frac{101}{3}+\frac{37}{27}=\frac{946}{27}$ 
        & $\frac{202}{3}+\frac{107}{27}=\frac{1925}{27}$\\
         SW of matching $A,C$ 
        & $\frac{67}{2}+\frac{407}{270}=\frac{4726}{135}$ 
        & $67+\frac{1177}{270}=\frac{19267}{270}$\\
    \end{tabular}}

Thus, when $s_A=1/3$,
\[
\SW(A,B)-\SW(A,C)=\frac{4}{135}>0,
\]
whereas when $s_A=2/3$,
\[
\SW(A,B)-\SW(A,C)=-\frac{17}{270}<0.
\]
So the welfare-maximizing allocation matches $A$ with $B$ at the low type and
with $C$ at the high type. On the other hand, $A$'s relative preference for
matching with $B$ rather than $C$ is
\[
v_A(s_A,s_B)-v_A(s_A,s_C)=\frac{1}{2}s_A,
\]
which is strictly larger for the high type. Therefore conditions (ii) and (iii)
hold, and by Observation~4 no Bayesian IC mechanism can optimize social
welfare on this instance.
    
\end{example}

\section{Approximately optimal IC mechanisms?}
\label{sec:approx-hardness}

In this section we move beyond exactly optimal mechanisms to approximately optimal ones. Our notion of approximation will be in expectation over the Bayesian prior, and we also move to in-expectation notions of IC and IR (Bayesian IC and interim IR). 

\subsection{An $\Omega(1)$-approx with one Sub-oS side + SC}

We saw in Example~\ref{example:mix-sub-sup} that when the valuations are mixed between Sub-oS and Sup-oS, it is impossible to exactly optimize the social welfare with an IC mechanism. We now show that in such case, as long as the Single-Crossing (SC) condition is still satisfied, it is still possible to recover a constant factor approximation. 
This is achieved by a simple mechanism that (i) ignores the valuations and true signals on one (random) side, and (ii) for the other side runs a simple mechanism with expected signals. 

\begin{lemma}
    Consider a monotone 
    instance whose non-negative valuations satisfy Single-Crossing (SC), and furthermore one side satisfies Sub-oS. Suppose further that the signals are independent. Then there is a Bayesian IC, ex-post IR 
    mechanism that obtains an $\Omega(1)$-approximation of the expected optimal social welfare. 
\end{lemma}

\begin{proof}

We begin by presenting an interim IR mechanism, and then modify it to obtain ex-post IR. \medskip

\noindent {\bf The interim IR mechanism:} We pick at random one side of the bipartite graph to be {\em active}, and the other side is {\em passive}. On the passive side, we ignore the true signals and take an arbitrary passive agent. Fixing this allocated passive agent, for the active side, we run a second-price auction for the right to be matched to the allocated passive agent.\medskip

\noindent {\bf Incentives:} For the passive side, incentives are not an issue because we don't even solicit reported signals. For the active side, (Bayesian) IC is inherited from second-price auction when we take expectation over the passive signals. (This step uses the independence of signals' distributions.) \medskip

\noindent {\bf Approximation:}
Observe that  $\Omega(v_A(s_A,0))$ can be recovered from the case where $A$'s side is active, and similarly $\Omega(v_B(s_B,0))$ from $B$'s side. Finally, by Claim~\ref{claim:SC+Sub-oS}, 
$    v_A(s_A,s_B) + v_B(s_B,s_A) \le O(v_A(s_A,0) + v_B(s_B,0))
$.\medskip

\noindent {\bf Modifying the mechanism to obtain ex-post IR:} Whenever an active winner bids truthfully and wins, the price they pay is at most their expected utility, with expectation taken over passive agent's signals. (Notice that the passive signal is independent of bids and outcomes on the active side.) Given the reported signal of the active winner, we can decompose their expected payment across different realizations of signal on the passive side such that the payment in each realization is at most the active winner's value, but the expectation is the same; charging this decomposed payment is ex-post IR. Notice that Bayesian IC is still preserved because (i) passive agent doesn't pay anything, and (2) the  expected active agent payment (with expectation over passive signals) and allocation are the same as in the interim IR mechanism. 


\end{proof}

\subsection{Hardness of approximation without SC}
\begin{theorem}\label{thm:hard-approx}
    There is a 
    monotone instance where no Bayesian IC mechanism can approximate the expected social welfare to within a constant factor.     
\end{theorem}

The rest of this subsection is devoted to the proof of Theorem~\ref{thm:hard-approx}.

    \subsubsection{Construction}
    We consider an  
    instance with one agent/vertex on the left side, and $K$ agents/vertices on the right side. Feasibility constraint is that we always select the left agent with some right agent. 

    \paragraph{Signals}
    The right agents have known signals $s_{R_k} := M^{-k}$ for sufficiently large $M = \omega(1)$. The left agent has signal drawn from the following equal-revenue-inspired distribution:
    $$
    s_L \sim \begin{cases}
        k & \text{w.p.~$M^{-k}$};\;\;\ \forall k \in [K]\\
        0 & \text{otherwise}
    \end{cases}
    $$
    (Note that this would basically be equal-revenue if we replace $k$ with $M^k$, which we will indeed do when we define the valuations on the right side. Note also that construction is discrete for simplicity, but it can be made continuous by adding arbitrarily small mass between signals.)

    \paragraph{Values}
    The $k$-th right vertex's value for being selected with the left agent is given by:
    $$
    v_{R_k}(s_{R_k},s_L) :=  M \cdot M^k \cdot \mathbbm{1}\{s_L \ge k\}.
    $$
    In words, the $k$-th agent vertex has value $M^{k+1}$ for matching with the left agent if it's signal is $\ge k$, and zero otherwise. Intuitively, the separate $M$ factor guarantees that the right agents contribute much more to the optimal social welfare than the left vertex; and each main part $M^k \cdot \mathbbm{1}\{s_L \ge k\}$ captures one ``step'' of the equal revenue distribution. 

    The left vertex's value for being selected with a right agent with signal $s_{R_k}$ is given by:
    $$
    v_L(s_L, s_{R}) := s_{R} \cdot \mathbbm{1}\{M^{-s_L} < s_R\}.
    $$

    Note that both $v_{R_k},v_L$ value functions are monotone non-decreasing in both of their inputs.



    \paragraph{Warm-up: the optimal allocation}
    Note that for sufficiently large $M$, almost the entire social welfare comes from the values of the right side agents. 
    Specifically, without incentives, selecting right agent $k$ whenever the left agent has signal $s_L = k$ gives expected right-value of 
    \begin{gather}\label{eq:SW}
        \sum_{k=1}^K\Pr[s_L=k] v_{R_k}(s_{R_k},k) = \sum_{k=1}^K M^{-k} \cdot  M^{k+1} = MK.
    \end{gather}
    
    \subsubsection{Analysis}
    We don't have to worry about incentives for the right agents because we know their signal. Thus we will focus on showing that no left-agent-IC mechanism can achieve a constant fraction of the utility in~\eqref{eq:SW}.

    Towards a contradiction, fix a generic mechanism that, given reported signal $\hql$ from the left agent, charges price $p_{\hql}$ and selects the left agent to be matched with a right agent drawn from distribution $x_{\hql} \in \Delta(K)$.

    \paragraph{Typical values}
    We say that $k\in[K]$  is {\em typical} if $x_k$ assigns at least $\Omega(1)$ total probability to right agent $R_k$.

    \begin{claim}\label{claim:typical}
        In any constant factor approximation mechanism, $\Omega(1)$-fraction of the $k$s are typical.
    \end{claim}
    \begin{proof}[Proof sketch]
        For any atypical $k$, the total contribution of value to the $k$-th summand in~\eqref{eq:SW} is $o(M)$. If only $o(1)$-fraction of $k$s are typical, the total social welfare is $o(KM)$.
    \end{proof}

    \paragraph{$k$-usual}
    For a given $k$, we say that another $k'$ is {\em $k$-usual}%
    \footnote{Here ``typical'' would capture the meaning better than ``usual'', but we use $k$-usual to avoid confusion with typical as defined above.} if $x_k$ assigns at most $o(1)$ probability to $R_{k'}$. 

    \begin{claim}\label{claim:usual}
    For any $k$, all but at most $o(1)$-fraction of $k'$ are $k$-usual. 
    \end{claim}
    \begin{proof}[Proof sketch]
        $x_k$ has to spread its $1$ total probability across $K = \omega(1)$ different $k'$s, so only $O(1) = o(K)$ can be unusual. 
    \end{proof}

    \paragraph{Deriving a contradiction}
    Suppose by contradiction that we have a constant factor approximation mechanism. 
    By Claim~\ref{claim:typical}, a constant fraction of $k$s are typical. By Claim~\ref{claim:usual}, if we select a random pair of typical $k < k'$,  with high probability they would be usual with respect to each other (i.e.~$k$ is $k'$-usual and vice versa). In particular, such a pair exists.

    Now consider the left agent's utility in the following 4 scenarios:
\begin{description}
    \item [True signal $s_L = k$; reported signal $\hql = k$] Expected utility is given by:
    $$\E[u_L] = \sum_{\ell=1}^K x_k(\ell) \cdot 
    v_L(k,M^{-\ell}) - p_k = \sum_{\ell=1}^K  x_k(\ell) \cdot{M^{-\ell}} \cdot \mathbbm{1}\{k > \ell\} - p_{k};$$
    \item [True signal $s_L = k$; reported signal $\hql = k'$] $$\E[u_L] = \sum_{\ell=1}^K x_{k'}(\ell) \cdot {M^{-\ell}} \cdot \mathbbm{1}\{k > \ell\} - p_{k'};$$
    \item [True signal $s_L = k'$; reported signal $\hql = k$] $$\E[u_L] = \sum_{\ell=1}^K x_k(\ell) \cdot {M^{-\ell}} \cdot \mathbbm{1}\{k' > \ell\} - p_{k};$$
    \item [True signal $s_L = k'$; reported signal $\hql = k'$] $$\E[u_L] = \sum_{\ell=1}^K x_{k'}(\ell) \cdot {M^{-\ell}} \cdot \mathbbm{1}\{k' > \ell\} - p_{k'}.$$
\end{description}
IC constraints demand that the utilities in the first and fourth rows are greater than or equal to  the utilities in second and third rows, respectively. Summing those two constraints, the payments and any allocations outside $[k,k')$ cancel, and we're left with:
\begin{align}\label{eq:IC-kk'}
\sum_{\ell = k}^{k'-1} (x_{k'}(\ell)-x_k(\ell)) M^{-\ell} \ge 0.    
\end{align}

By the assumption that $k$ is typical, $x_k(k) = \Omega(1)$. By the assumption that $k$ is $k'$-usual, we have that $x_{k'}(k) = o(1)$. 
Therefore, the LHS of~\eqref{eq:IC-kk'} is at most $(o(1)-\Omega(1))M^{-k} + O(M^{-k-1}) < 0$ ---  a contradiction to~\eqref{eq:IC-kk'}!
\qed


\section{Price-of-Anarchy of FPA}
\label{sec:poa}
In this section we analyze the two respective variants of First-Price Auctions (FPA) for our settings under the lens of Price of Anarchy (PoA). In particular, we focus on mapping out what assumptions are necessary to guarantee constant PoA. We begin with a cautionary tale of a simple counterexample that satisfies the conditions for our mechanism (Theorem~\ref{thm:sufficient-IC}) yet has unbounded PoA under either variant of FPA.

\begin{example}[Unbounded PoA with Sup-oS valuations] 

\noindent {\bf Construction:} We have a symmetric construction with 6 agents (3 on each side):
\begin{itemize}
    \item A-type agents (one on each side) have signal $s_A = M$ (for some arbitrarily large $M$) and value $v_A(s_A,s') = s_A \cdot s'$
    \item B-type agents (two on each side) have signal $s_B = 0$ and value $v_B(s_B,s') = 1 + s_B \cdot s'$.
\end{itemize}
\vspace{0.2in}

\noindent {\bf Properties satisfied by this construction:} Sup-oS and Signal-homogeneous.\medskip

\noindent {\bf Analysis of PoA:}
Suppose the A-agents on both sides bid $0$ and all the B-agents bid value $1$ (in MDV-blind) or signal $0$ (in MDV-aware). 
\begin{itemize}
    \item This is a (pure) Nash equilibrium because A-agents have no incentive to raise their bid and be matched to a $0$-signal B-agent. B-agents have no incentive to lower their bids because of the competition with other B-agents.
    \item The PoA is unbounded: the social welfare of this equilibrium is $2$, but the optimal allocation matches the A-agents for a social welfare of $2M^2$
\end{itemize}

\end{example}

In the rest of this section, we first extend the smoothness framework~\cite{roughgarden2015intrinsic,SyrgkanisT13} to matchdependent valuations (Subsection~\ref{sub:smoothness}). The proof technique we use is standard, but we cannot use off-the-shelf existing Smoothness theorems because they do not capture matchdependent or even interdependent valuations; having our definition of smoothness in its more general form could be of independent interest to researchers working on either domain.  
We then use this smoothness framework to give an $\Omega(1)$ bound on PoA for MDV-aware auction assuming Sub-oS and SC (Subsection~\ref{sub:MDV-aware}). Our last couple of results bound the PoA of MDV-blind auction in a different setting: first, we give an easy $\Omega(1)$  bound in the special case where  $v_i(s_i,s_j) = s_i\cdot s_j$ for all $i,j$ (Subsection~\ref{sub:PoA-product}); then in Section~\ref{sec:Vanilla-FPA}, we extend this result to a much more general setting of where $v_i(s_i,s_j) = f(s_i,s_j)$ for {\em any} bi-monotone function $f$.

\subsection{Smoothness framework for interdependent and matchdependent valuations}\label{sub:smoothness}

\begin{definition}[Agent strategy (profile)]
   A {\em strategy} $B_i$ is a (possibly randomized) mapping from agent $i$'s signal $s_i$ to bid $b_i$. A {\em strategy profile} $B$ is a vector of strategies, one for each agent. (Note $B$ maps a profile of signals $s$ to a profile of bids $b$, but each $s_i$ only depends on $b_i$.)
\end{definition}

\begin{definition}[Auction instance]
An auction instance is defined by a distribution $\mathcal{S}$ over signal profiles, a profile of values $v$, and a set $\Omega$ of feasible outcomes.  
\end{definition}

\begin{definition}[Smooth mechanisms]\label{def:smooth}
    Given an auction instance $(\mathcal{S},v,\Omega)$, a mechanism $\mathcal{M}$ is {\em $(\lambda,\mu)$-smooth} if 
    there exists a strategy profile $B^{'}$ (the ``deviation''), such that for any strategy profile $B$ (the ``equilibrium''), we have that 
    $$
    \sum_i \E_{s\sim \mathcal{S}} \left[U_i(\mathcal{M}(B^{'}_i(s_i),B_{-i}(s_{-i})),s)\right] \ge \E_{s\sim \mathcal{S}} \left[\lambda OPT(s) - \mu \sum_i p_i(\mathcal{M}(B(s)))\right],
    $$
    where $OPT(s)$ is the social welfare at the optimal allocation given $s$, $\mathcal{M}(B(s))$ is the mapping of the mechanism applied to the bid vector, $U_i$ is agent $i$'s utility from the outcome, and $p_i$ is her payment. 
\end{definition}

We're now ready to state our extension of the smoothness framework to the MDV setting. We remark that for private valuations, ex-ante individual rationality (ex-ante IR) is usually an innocuous assumption about the mechanism. However for the MDV-aware setting it is possible to construct pathological instances where there exist even pure equilibria that do not satisfy IR. Thus we explicitly make IR an assumption about the BNE played rather than in general about the mechanism.

\begin{proposition}[Smoothness implies bounded PoA]
    If a mechanism is $(\lambda,\mu)$-smooth for $\lambda \ge 0$ and $\mu \ge 1$, then the PoA across all ex-ante individually rational BNE is at least $\lambda/\mu$
\end{proposition}

\begin{proof}
Suppose that $B$ is a BNE \aviad{is B-CCE enough?}. 
Then no player wants to unilaterally deviate to $B^{'}$:
\begin{align}
    \E_s \left[U_i(\mathcal{M}(B_i(s_i),B_{-i}(s_{-i})),s)\right]  & \ge \E_s \left[U_i(\mathcal{M}(B^{'}_i(s_i),B_{-i}(s_{-i})),s)\right] \nonumber.
    \end{align}

Summing over all $i$ and applying smoothness, we have:
    \begin{align}
 & \E_s \left[\sum_iU_i(\mathcal{M}(B_i(s_i),B_{-i}(s_{-i})),s)\right] \ge \E_{s\sim \mathcal{S}} \left[\lambda OPT(s) - \mu \sum_i p_i(\mathcal{M}(B(s)))\right].  \nonumber
\end{align}

Therefore 
\begin{align}\label{eq:quasi-linear-smooth}
    \SW(\mathcal{M},B) &= \E_s \left[\sum_i U_i(\mathcal{M}(B_i(s_i),B_{-i}(s_{-i})),s)\right] 
     + \E_{s\sim \mathcal{S}} \left[ \sum_i p_i(\mathcal{M}(B(s)))\right] && \text{(Quasi-linear utilities)} \nonumber \\
     & \ge \E_{s\sim \mathcal{S}} \left[\lambda OPT(s) - (\mu-1) \sum_i p_i(\mathcal{M}(B(s)))\right] .  
\end{align}

By individual rationality, $\SW(\mathcal{M},B) \ge \E_{s\sim \mathcal{S}} \left[ \sum_i p_i(\mathcal{M}(B(s)))\right]$. Plugging into \eqref{eq:quasi-linear-smooth}, we get:

\begin{align*}
    \mu \SW(\mathcal{M},B) \ge \E_{s\sim \mathcal{S}} \left[\lambda OPT(s)\right].
\end{align*}
    
\end{proof}

\subsection{MDV-aware FPA: SC + Sub-oS}\label{sub:MDV-aware}
\begin{theorem}
    Suppose we have an 
    instance where every agent $i$ has monotone, SC, and Sub-oS valuations, and the signals are drawn independently from known priors. Then every ex-ante individually rational BNE of the MDV-aware FPA has expected social welfare within constant factor of the expected optimum-allocation social welfare. 
\end{theorem}

\begin{proof}
We prove the stronger claim that the MDV-aware FPA is
$(1/4,8)$-smooth according to Definition~\ref{def:smooth}.
In particular, we will construct a single randomized deviation strategy
$B'$ that works against every strategy profile $B$.

For any bid vector $b$, let
\[
P(b):=\sum_k p_k(\mathcal M(b))
     =\max_{(\ell,r)\in L\times R}
       \bigl(v_\ell(b_\ell,b_r)+v_r(b_r,b_\ell)\bigr)
\]
be the total payment, or equivalently the maximum reported welfare
of an edge.

For each agent $i$, let the \emph{half-value bid}
$b_i^{(1/2)}(s_i)$ satisfy
\[
 v_i\bigl(b_i^{(1/2)}(s_i),0\bigr)
 =\frac12\bigl(v_i(s_i,0)+v_i(0,0)\bigr).
\]
We choose $b_i^{(1/2)}(s_i)\in[0,s_i]$, which exists by continuity
and self-monotonicity. When $s_i$ is fixed, we abbreviate
$b_i^{(1/2)}(s_i)$ to $b_i^{(1/2)}$.

Our deviation will randomize between two bids:
\begin{itemize}
  \item \textbf{The zero bid}, in which agent $i$ reports $0$ regardless of
        their signal; and
  \item \textbf{The half-value bid} $b_i^{(1/2)}$, which extracts a constant
        fraction of the agent's standalone value, subject to a deduction
        proportional to the original payments.
\end{itemize}

The half-value bid does the main work of recovering the optimal welfare.
We will show pointwise that, for every signal profile $s$, bid vector $b$,
and agent $i$,
\begin{equation}\label{eq:half-value-guarantee}
\boxed{
\underbrace{
 U_i(b_i^{(1/2)},b_{-i})
 \ge \frac12 v_i(s_i,0)-\frac32P(b)
}_{\text{Half-value bid guarantee}}
}
\end{equation}

If we could apply this inequality only to the highest-standalone-value
agent on each side, the desired smoothness inequality would follow
immediately. The difficulty is that smoothness sums the deviation
utilities of \emph{all} agents: the other agents' utilities need not be
nonnegative, because the reported signal of a matched partner may exceed
that partner's true signal.

Zero bids offer a useful fallback, but raise two further issues.
First, even a zero bid can result in negative utility when an agent is
matched with an overbidding partner. Nevertheless, we will show that,
under fixed, bid-independent tie-breaking, only agents in the originally
winning edge can win after individually lowering their bids to zero.
Their aggregate possible loss is at most $2P(b)$.

Second, an agent cannot tell from their own signal whether they are the
highest-standalone-value agent on their side. We address this using an
interim probability $q_i(s_i)$, computed from the known signal priors,
and use the half-value bid with this probability and the zero bid
otherwise. Independence of signals controls the resulting correlation
with the original payments.

\subsubsection*{The half-value bid guarantee}

Fix an arbitrary strategy profile $B$, a realization $s$, and the
corresponding original bid vector $b=B(s)$ (including a realization of
any randomization in $B$). Fix an agent $i$ and consider its half-value
bid $b_i^{(1/2)}$. We prove~\eqref{eq:half-value-guarantee} by considering
the outcome when only $i$ replaces $b_i$ with $b_i^{(1/2)}$.

\noindent\textbf{Case 1: $i$ loses after bidding $b_i^{(1/2)}$.}
The edge winning under $(b_i^{(1/2)},b_{-i})$ does not contain $i$, so its
reported welfare is unchanged at the original vector $b$. Consequently,
$P(b)\ge P(b_i^{(1/2)},b_{-i})$. Taking any feasible partner $j$ of $i$ and
using the fact that the mechanism maximizes reported edge welfare,
nonnegativity, and monotonicity, we have
\begin{align*}
P(b)
&\ge P(b_i^{(1/2)},b_{-i})\\
&\ge v_i(b_i^{(1/2)},b_j)+v_j(b_j,b_i^{(1/2)})\\
&\ge v_i(b_i^{(1/2)},b_j)\\
&\ge v_i(b_i^{(1/2)},0)
 =\frac12(v_i(s_i,0)+v_i(0,0))
 \ge\frac12v_i(s_i,0).
\end{align*}
Since $i$ loses,
$U_i(b_i^{(1/2)},b_{-i})=0
\ge v_i(s_i,0)/2-3P(b)/2$, as required.

\noindent\textbf{Case 2: $i$ wins after bidding $b_i^{(1/2)}$.}
Let $j$ be the partner with whom $i$ is matched after its deviation.
By monotonicity in the partner's true signal,
\begin{align*}
 U_i(b_i^{(1/2)},b_{-i})
 &=v_i(s_i,s_j)-v_i(b_i^{(1/2)},b_j)\\
 &\ge v_i(s_i,0)-v_i(b_i^{(1/2)},0)
       -\bigl(v_i(b_i^{(1/2)},b_j)
              -v_i(b_i^{(1/2)},0)\bigr).
\end{align*}
The increment charged on account of $j$'s bid satisfies
\begin{align*}
 v_i(b_i^{(1/2)},b_j)-v_i(b_i^{(1/2)},0)
 &\le v_j(b_j,b_i^{(1/2)})-v_j(0,b_i^{(1/2)})
      &&\text{(SC for $j$'s signal)}\\
 &\le v_j(b_j,0)-v_j(0,0)
      &&\text{(Sub-oS for $v_j$)}\\
 &\le v_j(b_j,b_i)
      &&\text{(nonnegativity and monotonicity)}\\
 &\le v_i(b_i,b_j)+v_j(b_j,b_i)
      &&\text{(nonnegativity)}\\
 &\le P(b)
      &&\text{(maximizing reported welfare)}.
\end{align*}
Here $(i,j)$ is a feasible edge, since it wins after the deviation,
and hence is also available at the original bids $b$.

It follows that
\begin{equation}\label{eq:half-value-intermediate}
 U_i(b_i^{(1/2)},b_{-i})
 \ge v_i(s_i,0)-v_i(b_i^{(1/2)},0)-P(b)
 =\frac12(v_i(s_i,0)-v_i(0,0))-P(b).
\end{equation}
For any feasible partner $j$, monotonicity and nonnegativity give
\[
 P(b)\ge v_i(b_i,b_j)+v_j(b_j,b_i)
      \ge v_i(b_i,b_j)\ge v_i(0,0).
\]
Using $v_i(0,0)\le P(b)$ in~\eqref{eq:half-value-intermediate}
yields
\[
 U_i(b_i^{(1/2)},b_{-i})
 \ge\frac12v_i(s_i,0)-\frac32P(b),
\]
completing the proof of~\eqref{eq:half-value-guarantee} in both cases.

\subsubsection*{Wishful analysis when exactly the highest pair use the half-value bid}

We first bound the possible loss from zero bidding.
Let $(\ell,r)$ be the edge winning under the original bid vector $b$.
If $i\notin\{\ell,r\}$, lowering $b_i$ to $0$ cannot make $i$ win:
reported welfare of every edge incident to $i$ weakly decreases,
whereas the originally winning edge is unchanged. With a fixed,
bid-independent priority order for ties, that winning edge remains
preferred to every edge incident to $i$. Thus
$U_i(0,b_{-i})=0$ for all originally losing agents.

If $i\in\{\ell,r\}$ and wins after its zero-bid deviation with
some partner $j$, then
\begin{align*}
 U_i(0,b_{-i})
 &=v_i(s_i,s_j)-v_i(0,b_j)\\
 &\ge -v_i(0,b_j)\\
 &\ge -v_i(b_i,b_j)\\
 &\ge -P(b).
\end{align*}
If such an agent loses after bidding zero, their utility is zero.
In particular, for \emph{any} coefficients $\theta_i\in[0,1]$,
possibly depending on $s$ and $b$,
\begin{equation}\label{eq:zero-bid-weighted-guarantee}
\boxed{
\underbrace{
 \sum_i\theta_i U_i(0,b_{-i})\ge -2P(b)
}_{\text{Zero-bid guarantee}}
}
\end{equation}

For the fixed signal profile $s$, let $\hat\ell$ maximize
$v_\ell(s_\ell,0)$ over $\ell\in L$, and let $\hat r$ maximize
$v_r(s_r,0)$ over $r\in R$, resolving ties by a fixed priority order.
These agents need not be the welfare-optimal pair. By definition,
\[
 v_{\hat\ell}(s_{\hat\ell},0)
 =\max_{\ell\in L}v_\ell(s_\ell,0),
 \qquad
 v_{\hat r}(s_{\hat r},0)
 =\max_{r\in R}v_r(s_r,0).
\]
By Claim~\ref{claim:SC+Sub-oS},
\begin{equation}\label{eq:max-standalone-benchmark}
 \Opt(s)\le
 2\bigl(v_{\hat\ell}(s_{\hat\ell},0)
       +v_{\hat r}(s_{\hat r},0)\bigr).
\end{equation}

As a thought experiment, suppose we could instruct precisely the two
agents in $T(s):=\{\hat\ell,\hat r\}$ to bid $b_i^{(1/2)}$, and all remaining
agents to bid zero. Summing~\eqref{eq:half-value-guarantee} over the two
agents in $T(s)$, and using~\eqref{eq:zero-bid-weighted-guarantee}
for everyone else, gives
\begin{align*}
 &\sum_{i\in T(s)}U_i(b_i^{(1/2)},b_{-i})
     +\sum_{i\notin T(s)}U_i(0,b_{-i})\\
 &\qquad\ge
 \frac12\bigl(v_{\hat\ell}(s_{\hat\ell},0)
             +v_{\hat r}(s_{\hat r},0)\bigr)
       -3P(b)-2P(b)\\
 &\qquad\ge\frac14\Opt(s)-5P(b).
\end{align*}
This is the ideal calculation, but it is \emph{not} a valid Bayesian
deviation rule: deciding whether $i\in T(s)$ generally requires knowing
other agents' signals. We next implement this selection in expectation
using each agent's own signal.

\subsubsection*{A feasible deviation strategy using interim probabilities $q_i(s_i)$}

For every agent $i$, define
\begin{equation}\label{eq:highest-probability}
 q_i(s_i)
 :=\Pr_{s_{-i}}\bigl[
     i\text{ has the highest standalone value
     on their side}\mid s_i\bigr],
\end{equation}
using the fixed tie-breaking convention for equal standalone values.
This probability depends only on $s_i$, the valuation functions, and
the known priors, not on the bidding profile $B$. 

The interim probabilities satisfy the following useful equalities when summed across all bidders:
\begin{align}
 \sum_i\E_s[q_i(s_i)]&=2,\label{eq:q-two}\\
 \sum_i\E_s[q_i(s_i)v_i(s_i,0)]
   &=\E_s[v_{\hat\ell}(s_{\hat\ell},0)
         +v_{\hat r}(s_{\hat r},0)].\label{eq:q-max}
\end{align}
Indeed, on each side exactly one bidder is the designated highest-value
bidder at each realization, and conditioning its indicator on its own
signal gives $q_i(s_i)$.

Define the randomized deviation strategy $B'$ by
\begin{equation}\label{eq:randomized-half-zero-deviation}
\boxed{
 B'_i(s_i)=
 \begin{cases}
 b_i^{(1/2)}(s_i),&\text{with probability }q_i(s_i),\\
 0,&\text{with probability }1-q_i(s_i).
 \end{cases}
}
\end{equation}
The random choices can be made privately and independently by bidders.

We next control the correlation between these activation probabilities
and the original payments. For each $i$, define $P_{-i}(b_{-i})$ to be the total payment if $i$ doesn't participate, i.e.,
\[
 P_{-i}(b_{-i})
 :=\max\Bigl(
 \{v_k(b_k,b_j)+v_j(b_j,b_k):
        (k,j)\in L\times R,\ i\notin\{k,j\}\}
        \cup\{0\}\Bigr).
\]
Thus $0\le P_{-i}\le P$. Fix any edge $(\ell,r)$ maximizing the
reported welfare under $b$. If $i\notin\{\ell,r\}$, removing $i$
leaves that edge available, so $P_{-i}=P$. Therefore
\begin{equation}\label{eq:edge-removal}
 \sum_i\bigl(P(b)-P_{-i}(b_{-i})\bigr)\le 2P(b).
\end{equation}
In particular, as $0\le q_i\le1$,
\[
 \sum_iq_i(s_i)\bigl(P-P_{-i}\bigr)\le2P.
\]

By independence of signals (and independent strategy randomization),
$q_i(s_i)$ is independent of $P_{-i}(B_{-i}(s_{-i}))$. Hence,
using~\eqref{eq:q-two} and~\eqref{eq:edge-removal},
\begin{align}
 \E\left[P(b)\sum_iq_i(s_i)\right]
 &=\sum_i\E[q_i(s_i)P_{-i}(b_{-i})]
       +\E\left[\sum_iq_i(s_i)(P-P_{-i})\right]\nonumber\\
 &\le\sum_i\E[q_i(s_i)]\E[P_{-i}]+2\E[P]\nonumber\\
 &\le4\E[P].\label{eq:q-payment-correlation}
\end{align}
All expectations here include signals and any relevant randomization.

Finally, for every fixed $s,b$, the expectation over the private
randomness of the deviations~\eqref{eq:randomized-half-zero-deviation}
is
\[
 \sum_i\E_{B'_i}\bigl[U_i(B'_i(s_i),b_{-i})\bigr]
 =\sum_iq_i(s_i)U_i(b_i^{(1/2)},b_{-i})
  +\sum_i(1-q_i(s_i))U_i(0,b_{-i}).
\]

Applying~\eqref{eq:half-value-guarantee} and
\eqref{eq:zero-bid-weighted-guarantee}, then taking expectations over
$s$ and any original-strategy randomness, we obtain
\begin{align*}
 \sum_i\E[U_i(B'_i(s_i),B_{-i}(s_{-i}))]
 &\ge\frac12\sum_i\E[q_i(s_i)v_i(s_i,0)]
      -\frac32\E\left[P\sum_iq_i(s_i)\right]-2\E[P]
      &&\text{(Eqs.~\eqref{eq:half-value-guarantee}
                and \eqref{eq:zero-bid-weighted-guarantee})}\\
 &\ge\frac12\E[v_{\hat\ell}(s_{\hat\ell},0)
               +v_{\hat r}(s_{\hat r},0)]-8\E[P]
      &&\text{(Eqs.~\eqref{eq:q-max}
                and \eqref{eq:q-payment-correlation})}\\
 &\ge\frac14\E[\Opt(s)]-8\E[P]
      &&\text{(Eq.~\eqref{eq:max-standalone-benchmark}).}
\end{align*}

This is exactly the smoothness inequality of
Definition~\ref{def:smooth}, with
$(\lambda,\mu)=(1/4,8)$. Crucially, the deviation strategy $B'$ in
\eqref{eq:randomized-half-zero-deviation} was defined independently of
$B$, so the inequality holds for \emph{every} strategy profile $B$.

By the smoothness proposition, every ex-ante individually rational BNE
therefore satisfies
\[
 \frac{\E[\SW(B)]}{\E[\Opt(s)]}
 \ge \frac{1/4}{8}=\frac1{32},
\]
\end{proof}

\subsection{MDV-blind FPA: $v_i(s_i,s_j) = s_i \cdot s_j$}\label{sub:PoA-product}
In the special case where the value of agent $i$ takes the form $v_i(s_i,s_j) = s_i \cdot s_j$, the MDV-blind FPA performs well:

\begin{claim}\label{claim:product-PoA}
    Suppose we have an 
    instance where every agent $i$ has value $v_i(s_i,s_j) = s_i \cdot s_j$ and the signals are drawn independently from known priors. Then the expected PoA of the MDV-blind FPA is $(1-1/e^2)^2 \approx 0.748$.
\end{claim}

We highlight that this very special case is already interesting because the standard smoothness framework\footnote{Specifically, the example has a strategy profile where no deviation satisfies a smoothness bound. We note that this rules out PoA bounds via {\em universal} smoothness, aka the more standard approach (a-la our Definition~\ref{def:smooth}) where smoothness is shown with respect to any strategy profile $B$ rather than the special case where $B$ is a Nash equilibrium. One could also consider a more restricted form of smoothness where we find a suitable $B'$ for any Nash equilibrium $B$; however that approach is in fact equivalent to directly proving a PoA bound so it is unlikely to give a simpler proof. (In other contexts, universal smoothness also has advantages towards composability and extensions to solution concepts beyond Nash equilibrium.)} hits a barrier for matchdependent values, even for the very special case of full information

\begin{example}[Limitation of smoothness framework with Sup-oS valuations]

\noindent {\bf Construction:} We have a symmetric construction with 2 agents on each side:
\begin{itemize}
    \item A-type agents (one on each side) have signal $s_A = M$ (for some arbitrarily large $M$).
    \item B-type agents (two on each side) have signal $s_B = 1$.
\end{itemize}

\noindent {\bf Limitation of smoothness:}
Suppose  A-agents bid $0$ and B-agents $1$. 
\begin{itemize}
    \item Note that, of course, this is not a Nash equilibrium (otherwise the PoA would be unbounded), but in the smoothness framework we require a deviation for {\em any} bid vector. 
    \item Each A-agent can only deviate to win the auction on their side, but they only derive value $M$ from being matched to the B-agent on the other side. 
    \item In contrast, the optimal allocation (A,A) has social welfare $2M^2$.
\end{itemize}
    
\end{example}

\begin{proof}[Proof of Claim~\ref{claim:product-PoA}]
    Since each agent's value is linear in the expected signal of its match, we can just replace it with the expectation. Thus the FPA on each side of the bipartite instance is equivalent to a standard (private value) FPA with value scaled down by the expected signal of the other side. By~\cite{JinL22} the PoA on each side is  $1-1/e^2$. By independence, the expected value of the winners (respectively the optimal pair) is just the product of expected signals of the  winners on each side (respectively, highest-signal agent on each side). Hence we lose exactly a $1-1/e^2$ factor on each side for a combined $(1-1/e^2)^2$.
\end{proof}

In Section~\ref{sec:Vanilla-FPA} we prove that the PoA remains bounded if we replace $s_i \cdot s_j$ by any function of the signals --- as long as all agents have the same function mapping signals to values. The proof is inspired by the special case of $s_i \cdot s_j$, but without appealing to the bilinearity it is significantly more involved. 

\section{MDV-blind FPA with identical values}\label{sec:Vanilla-FPA}

In this section we analyze the PoA of the vanilla FPA when the value of agents with respective signals $s_i,s_j$ for being matched is $f(s_i,s_j)$, i.e.~we have the constraint that both agents have the same value. We assume that $f$ is strictly monotone in both inputs. 

\begin{theorem}\label{thm:PoA-identical}
    Consider an instance 
    such that both sides of any matched pair ($i$ and $j$) receive identical value $f(s_i,s_j)$ as a function of their respective signals, where $f$ is strictly bi-monotone increasing. Suppose further that agents draw their signals independently (but from possibly non-identical distributions). Then the PoA of the MDV-Blind FPA auction is $\Omega(1)$.
\end{theorem}

\begin{remark}The proof assumes for simplicity that the distributions are non-atomic  and equilibrium bids are deterministic functions of values. The general case should follow by appropriate tie-breaking and infinitesimal perturbations.
\end{remark}

The rest of this section is devoted to the proof of Theorem~\ref{thm:PoA-identical}. We begin with a brief overview: the main challenge is that in general the max-signal agent on each side may only win their respective auction with negligible probability~\cite{Jin25-private}. And a-priori, when there are arbitrarily strong complementarities, if the left-side max-signal agent only wins with arbitrarily small probability, we do not have a good handle to bound the expected value of any right-side agent. 

To overcome the aforementioned difficulty, we prove (roughly, see Proposition~\ref{prop:PoA-probability}) that if a max-value agent on the left side wins with probability at most $\pi$, then the value of the median%
\footnote{Interestingly, this result is false if we replace ``median'' with ``average''~\cite{Jin25-private}!}
agent who beats it is at least a $(1-O(\pi))$-approximation of the max value.
In fact, for this result we can just take expectation over the right-side valuations and bids, so we can formalize the proposition statement purely in the standard private value model. 

At a high level, this result about probability-of-winning vs approximation-factor in the single side case, 
immediately implies that the typical equilibrium winner on the left side has an almost optimal ($(1-O(\pi))$-approximation) value for being matched to the typical equilibrium winner on the right side. 
Our main remaining task is to establish that the typical equilibrium winner on the left side also has a non-trivial ($\Omega(1)$-approximation) guarantee for being matched to the {\em max-signal} agent on the right side%
\footnote{Of course their value for matching to the max-signal agent can only be higher than for matching to the typical winner, but the benchmark may also be higher.}. Once we establish that, it is easy to apply off-the-shelf PoA results to replace ``max-signal agent'' with ``typical equilibrium winner'' on the right side. 


\subsection{Preliminaries: value-probability trade-off with private values}
We next prove a proposition about the standard private-value FPA that might be of independent interest. We show that, roughly, in a standard private-value FPA, if agent $i_A$ has a high value $v_A$ that ``should'' win the auction then either: (i) it usually does win the auction; or (ii) it usually loses to a competitor with value  almost as high as $v_A$.
\begin{proposition}\label{prop:PoA-probability}
    Fix any BNE of the standard private values first-price auction, with agents' values drawn from independent (but possibly non-identical) distributions. 
    Let $D_{\max}$ denote the distribution of maximum of agents' values.
    \begin{itemize}
        \item Let $v_A$ be any value that is at least the median of $D_{\max}$, and let $i_A$ be any agent with $v_A$ in its support.
        \item Let $v_B \le v_A$ denote the median value of the agent winning the auction, conditioned on $i_A$ having the maximum value with $v_A$. 
    \end{itemize}
    If, conditioned on $i_A$ having the maximum value with $v_A$, $i_A$ has $\pi(i_A,v_A)$ probability of winning the auction, then 
        $$v_B \ge (1-4\pi(i_A,v_A))v_A.$$

\end{proposition}



\begin{proof}
Let $b_A$ denote agent $i_A$'s equilibrium bid given value $v_A$. 
Let $\hb_{B}$ denote the median bid winning the auction, conditioned on $i_A$ having the maximum value with $v_A$. 




    Instead of bidding $b_A$, agent $i_A$ could bid $\hb_B$, in which case her probability of winning would be at least 
    $$ \Pr[\text{$v_A$ is the max value}]\cdot\Pr[\text{$\hb_B$ is the max bid}|\text{$v_A$ is the max value}] \ge \frac{1}{2} \cdot \frac{1}{2} = \frac{1}{4}. $$
    On the other hand, under $i_A$'s equilibrium bid $b_A$, her probability of winning is at most
     $$ \Pr[\text{$i_A$ wins with bid $b_A$}] \le \Pr[\text{$i_A$ wins with bid $b_A$}|\text{$i_A$'s value $v_A$ is maximal}] = \pi (i_A,v_A). $$

    Because $b_A$ is a best response for $i_A$, she in particular doesn't want to deviate to bid $\hb_B$:
    \begin{gather*}
    \pi(i_A,v_A)(v_A - b_A) \; \ge \; \frac{1}{4}(v_A-\hb_B). 
    \end{gather*}

    Solving for $\hb_B$, we have that
    \begin{gather*}
        \hb_B \; \ge \; v_A - 4\pi(i_A,v_A)(v_A - b_A) \; \ge \; (1-4\pi(i_A,v_A))v_A. 
    \end{gather*}

    Finally, for any bidder that wins with positive probability in BNE, $v_B \ge \hb_B$.

\end{proof}

\subsection{The $\Opt$ graph}

The benchmark of optimal social welfare (``first-best'' in economics terminology) $\Opt$ is given by the sum of (integral over) contributions $f(s_L,s_R)$ from pairs of agents $(i_L,i_R)$ with respective signals  $(s_L,s_R)$, where each of these respective signals is the highest realized signal on its side. 

This decomposition of $\Opt$ induces an (infinite) bipartite graph with:
\begin{itemize}
    \item {\bf Vertices:} $(i,s)$ for each agent $i$ and signal $s$ in its support.
    \item {\bf Weighted edges:} $((i_L,s_L),(i_R,s_R))$, with weight proportional to:
    $$
(\Pr[(i_L,s_L)\; \text{is highest on left}])\cdot (\Pr[(i_R,s_R)\; \text{is highest on right}]) \cdot f(s_L,s_R).
$$
    \item {\bf Preprocessing:} Consider the distribution over maximum signals on the left-side; in order to apply Proposition~\ref{prop:PoA-probability}, we discard all left-vertices whose signal is below the median of this distribution, and similar for right-side vertices. By monotonicity and independence of valuation across the sides, this reduces the expected social welfare by at most a constant ($1/4$) factor. 
\end{itemize}
Henceforth whenever we refer to  fraction of edges, we mean fraction weighted as above; when we talk about a fraction of vertices, we mean weighted by the sum of weights of incident edges. 


\subsection{Culpable vertices}

Fix any BNE. For each agent $i$ with signal $s$, let  $\pi(i,s)$   denote the probability that it wins the respective auction on its side, conditioned on having the highest signal on its side (and with probability $1-\pi(i,s)$ it loses the auction, despite having the highest signal, due to the asymmetric bid shading at BNE with non-iid priors). 

We say that $(i_L,s_L)$ is {\em culpable} if, for at least $1/4$-fraction of its potential matches $(i_R,s_R)$, we have that $\pi(i_L,s_L)\le \pi(i_R,s_R)$, i.e.~if $((i_L,s_L),(i_R,s_R))$ don't get matched despite having the highest respective signals, it's at least as much $i_L$'s fault as it is $i_R$'s.

\begin{claim}\label{claim:culpable}
    At least half of the edges have at least one culpable endpoint.
\end{claim}

\begin{proof}
    For every edge, at least one endpoint has a (weakly) lower probability $\pi$. We say that this endpoint with lower $\pi$ ``covers'' the edge. Non-culpable vertices on each side can cover at most $1/4$-fraction of the edges, so in particular half of the edges must be covered by culpable vertices. 
\end{proof}

\subsection{Flexible and redundant vertices}

Fix $(i_L,s_L)$, and let $\qmL$ denote the median signal of the winner of the left-side auction, conditioned on $(i_L,s_L)$ having the highest signal. 
Let $\Opt(s_L)$ denote the expected value of a left-side agent with signal $s_L$ from being matched to the top-signal right-side agent. Let $\BNE(s_L)$ denote their expected value from being matched to the expected right-winner under equilibrium bids.

We define two additional properties for vertices:
\begin{itemize}
    \item {\bf Flexible:} We say that $(i_L,s_L)$ is {\em flexible} if $$\BNE(s_L) \ge (1/100)\Opt(s_L).$$ Intuitively, flexible vertices have high expected value with the winner of the auction on the other side, even if that winner does not have the highest true signal. 
    \item {\bf Redundant:} We say that vertex $(i_L,s_L)$  is {\em redundant} if $$\Opt(\qmL) \ge (1/100)\Opt(s_L).$$ Intuitively, even if redundant vertices lose the auction, the typical agent that beats them has approximately the same value from being matched to the optimal agent on the side.
\end{itemize}


\begin{lemma}\label{lemma:flexible}
    Every culpable vertex $(i_L,s_L)$ is flexible or redundant (or both).
\end{lemma}

\begin{proof}

Towards the proof, we define one more property of vertices, but this time it is a property of right-vertices with respect to a fixed left-vertex $(i_L,s_L)$: We say that a vertex $(i_R,s_R)$ is {\em snobby} (wrt $(i_L,s_L)$) if:
\begin{itemize}
    \item $\pi(i_R,s_R)\ge \pi(i_L,s_L)$, i.e.~$(i_R,s_R)$ has a weakly higher probability of winning its auction; AND
    \item $f(\qmL,s_R) < (1/10)f(s_L,s_R)$, i.e.~$(i_R,s_R)$ has negligible value for being matched with the typical agent that beats $s_L$.
\end{itemize}
Intuitively, being snobby is roughly analogous to $(i_R,s_R)$ not being culpable or flexible, but with respect to $(i_L,s_L)$ instead of on average over its neighbors.

    

Culpable $(i_L,s_L)$ means that $\ge 1/4$ of the contribution to $\Opt(s_L)$ comes from being matched to $(i_R,s_R)$s that 
satisfy the first condition for snobby (they have a higher chance of winning their auction).
If $\ge 1/2$-fraction of those $(i_R,s_R)$s (so $\ge 1/8$-fraction total) do not satisfy the second condition of snobby, then we immediately have that $\Opt(\qmL) \ge (1/80)\Opt(s_L)$ so $(i_L,s_L)$ is redundant. 
Henceforth, we assume that $\ge 1/8$-fraction of the $(i_R,s_R)$s are snobby.


 We now decompose $\BNE(s_L)$ and $\Opt(s_L)$ to the expected contributions from being matched with snobby or not snobby vertices:  $\BNE(s_L) = \BNE_S(s_L)+\BNE_{\neg S}(s_L)$ and $\Opt(s_L) = \Opt_S(s_L)+\Opt_{\neg S}(s_L)$.

Using this decomposition, 
\begin{align}\label{eq:BNEqmL-vs-BNEqL} 
    \BNE(\qmL) \; = \; \BNE_S(\qmL)+\BNE_{\neg S}(\qmL) \; < \; (1/10)\BNE_S(s_L) + \BNE_{\neg S}(s_L)
\end{align}
where $\BNE_S(\qmL)<(1/10)\BNE_S(s_L)$ follows by the second condition on snobby vertices, and $\BNE_{\neg S}(\qmL) \le \BNE_{\neg S}(s_L) $  follows by monotonicity and independence of signals on the left and right side.

By the $1/8$-lower bound on mass of edges to snobby vertices, we have that $\Opt_S(s_L) \ge (1/8)\Opt(s_L)$. 
Because snobby vertices have a weakly higher chance of winning their auctions (first condition), we have that 
\begin{align}\label{eq:BNE_S}
    \BNE_S(s_L) \; \ge \pi(i_L,s_L)\Opt_S(s_L) \; \ge \; \frac{\pi(i_L,s_L)}{8}\Opt(s_L) \;
     >  \; \frac{100\pi(i_L,s_L)}{8}\BNE(s_L),
\end{align}
where the last inequality follows by assuming wlog that $(i_L,s_L)$  is inflexible.

Therefore,
\begin{align*}
\BNE(\qmL) & < (1/10)\BNE_S(s_L) + \BNE_{\neg S}(s_L) &&\text{(Ineq.~\ref{eq:BNEqmL-vs-BNEqL} )}\\
                            & = \BNE(s_L) - (9/10)\BNE_S(s_L) \\
                            & < (1-10\pi(i_L,s_L))\BNE(s_L) &&\text{(Ineq.~\eqref{eq:BNE_S})}\\
\end{align*}
Finally, this is a contradiction to Proposition~\ref{prop:PoA-probability}.
\end{proof}

\subsection{Flexible edges or vertices imply high social welfare}

Combining Claim~\ref{claim:culpable} and Lemma~\ref{lemma:flexible}, we have that for at least $1/2$-fraction of the edges, at least one of the endpoints is redundant or flexible. In particular, assume that for $1/16$-fraction of the edges, the left endpoint is flexible (this is essentially wlog - the other cases follow a similar argument). Then in particular, the expected value of a left vertex from winning on those edges is at least $1/1600$-fraction of what it would have been if the right side always selected the top signal agent. Taking as a fraction of all edges (including ones that do not have a culpable endpoint), this is still at least $1/3200$.
By PoA analysis of first-price auction in the standard (private values) model~\cite{JinL22}, the expected value of the winner on the left side is at least $(1-1/e^2)$-approximation of that. Therefore the expected value of the winning pair at BNE is at least $(1/3200)\cdot(1-1/e^2) \Opt$. This completes the proof of Theorem~\ref{thm:PoA-identical}. \qed

\bibliographystyle{alpha}
\bibliography{bib}

\appendix

\end{document}